\documentclass[11pt,eqs]{article}
\usepackage{latexsym}
\usepackage{amsmath}
\usepackage{bbm}
\usepackage{hyperref}
\hypersetup{
	colorlinks=true,
	linkcolor=cyan,
	filecolor=magenta,      
	urlcolor=cyan,
}

\makeatletter
\newcommand\xleftrightarrow[2][]{%
	\ext@arrow 9999{\longleftrightarrowfill@}{#1}{#2}}
\newcommand\longleftrightarrowfill@{%
	\arrowfill@\leftarrow\relbar\rightarrow}
\makeatother

\title{{
		Double space formulation of bosonic and fermionic T-duality of coordinate dependent RR field}
	\thanks{Work supported in part by the Serbian Ministry of Education,Science and Technological Development.}}
\author{S. Dedi\'c, B. Nikoli\'c, D. Obri\'c \thanks{email: sonjadedic@protonmail.com, bnikolic@ipb.ac.rs, dobric@ipb.ac.rs}\\ {\it Institute of Physics, University of Kreagujevac, Radoja Domanovi\'ca 12, Serbia} \\ {\it Institute of Physics Belgrade, University of Belgrade, Pregrevica 118, Serbia} }

\begin{document}
	\maketitle
	\begin{abstract}
		In this article we will examine both bosonic and fermionic T-dualization of pure spinor formulation of type II superstring theory with coordinate dependent Ramond-Ramond (RR) field. All background fields, except RR field, will be held constant while RR field will have infinitesimal dependence on bosonic coordinates $x^\mu$. T-dualization of this theory will be performed in context of the double space formulation. In this formulation T-duality is considered as a permutation of starting coordinates ($x^\mu,\theta^\alpha, \bar{ \theta }^\alpha$) and their dual counterparts ($y_\mu, z_\alpha, \bar{z}_\alpha$).  Combining these two sets of coordinates into double coordinate $Z^M = (x^\mu,\theta^\alpha, \bar{ \theta }^\alpha,y_\mu, z_\alpha, \bar{z}_\alpha)^T$ and imposing that T-dual double coordinate ${}^\star Z^M$ transforms in the same way, we obtain how background fields transform under T-dual transformations.
	\end{abstract}
	
	\section{Introduction}
	\setcounter{equation}{0}
	
	T-duality is a fundamental property of superstring theory which connects theories defined on different space-times. Under this duality space-time fields of target theory transform in such a way that there is no change in partition function \cite{T-duality procedure 2}. Standard approach to obtain T-dual theories is Buscher procedure, where duality is performed along directions of translational isometry \cite{T-duality procedure 2,T-duality procedure 1}. On the field theory level, this procedure gives explicit map between fields of starting and dual theories. T-duality is originally defined on bosonic coordinates, however it is possible to extend Buscher procedure to fermionic coordinates \cite{Fermionic T-duality,Fermionic T-duality 2,Fermionic T-duality 3,Fermionic T-duality 4,Fermionic T-duality procedure}. In that case, Buscher procedure is performed along directions of fermionic translational isometry. 
	
	While Buscher procedure produces connection between two distinct types of superstrings, it is also possible to reformulate string theory in such a way that T-duality is manifest symmetry. This is done by doubling the coordinates, where we now work with theory that has both starting, $x^\mu$, and T-dual, $y_\mu$, coordinates \cite{dft,dd1,dd3,dd4,l1,l2,l3}. Originally formulated for bosonic strings, this approach combined space-time metric $G_{\mu\nu}$ and Kalb-Ramond field $B_{\mu\nu}$ into generalized metric $\mathcal{H}_{MN}$  operating on double space. Today, double space approach has been extended to work also on superspaces spanned by both bosonic and fermionic coordinates \cite{dd2,fdft}. Under this approach, T-duality is then simply a permutation of coordinates \cite{dspace 1,dspace 2,oDD 1,oDD 2, dd5, dd6, dd7, dd8, dd11, dd12, dd13}, while supersymmetric fields are encoded into generalized metric. 
	
	In this paper we will examine T-duality and double space formulation of type II superstring theory which propagates in superspace where all physical background fields are constant, except RR field strength. RR field strength has infinitesimal dependence on bosonic coordinated expressed as $C_\mu^{\alpha\beta} x^\mu$, where $C_\mu^{\alpha\beta}$ is infinitesimal constant antisymmetric under exchange of fermionic indices $\alpha$ and $\beta$. This exact model has been considered before in papers \cite{Nikolic Obric 1,Nikolic Obric 3} where T-duality has been performed and it has been show that this model when T-dualized exhibits both non-commutative and non-associative properties. Same model has been examined also in context of double space approach \cite{Obric Nikolic double space}. However, in cited paper, double space methods have only been applied to bosonic coordinates, where double space has been spanned by $Z=(x^\mu,y_\nu)^T$. T-duality was performed only along the bosonic directions while fermionic coordinates were left untouched. This gave rise to double space transformation laws that incorporated double currents which were made up of fermionic coordinates.   Recently, there has been work done on a model that is similar but simpler. This model had all background fields constant and it has been analyzed through the lens of double space \cite{Nikolic double space}. Where double space incorporated both fermionic and bosonic coordinates. Working with all fields constant meant that T-dual theory was commutative and it was shown that bosonic and fermionic T-dualities also commute. In this case double space transformation laws contained only generalized metric. Double current terms, that appeared in case where double space was only spanned by bosonic coordinates, were here incorporated in generalized metric. In this paper we would like to repeat the procedure done on this simpler model on our case and to compare results.
	
	First part of this paper will focus on  Buscher T-duality procedure. Unlike the work done in \cite{Nikolic Obric 3}, here we will perform both bosonic and fermionic dualities simultaneously. This is possible because bosonic and fermionic T-dualities commute as was shown in \cite{Nikolic Obric 3}. Our main goal here is to obtain T-dual transformation laws and T-dual action, which will be used in second part of the paper. Buscher procedure will be carried out by localizing translational isometries of both sets of coordinates, where we replace partial derivatives with covariant ones and introduce invariant coordinate to replace coordinate in RR field. This way we introduce additional degrees of freedom encoded in gauge fields that appear in covariant derivatives. These degrees of freedom will be removed with the help of Lagrange multipliers. This action allows us to fix gauge symmetry, which we do by fixing the starting coordinates in the action. The initial action is now a function of gauge fields and Lagrange multipliers. On the equations of motion for gauge fields we obtain the expressions for gauge fields. Inserting these expressions into gauge fixed action we obtain T-dual action. Since our background RR field depends on bosonic coordinate, $\beta^\pm$ functions appear in the transformation laws. $\beta^\pm$ functions are source of non-commutativity in T-dual theory. 
	
	Secon part of the paper will focus on utilizing T-dual transformation laws, that were obtain in previous part, and transcribing them in a form that is more suitable for double space approach. For this we will also need to find inverse T-dual transformation laws which can be obtained from ones we already have. By introducing "improved Kalb-Ramond field", "improved RR field" we are able to transcribe both sets of transformation laws into form that can be combined into generalized metric $\mathcal{H}_{MN}$ and double current $J_{M}$. Combining coordinates of starting and T-dual theory into one double coordinate $Z^M$ we are able to write T-dual transformation laws in terms of generalized metric and double current. Depending on chirality, we will have one metric and one current for both chiral states.	
	Emergence of double currents is direct consequence of $\beta^\pm$ functions and they do not appear in case with constant background fields \cite{Nikolic double space}. By demanding that T-duality leaves equations of motion of double theory unchanged we will be able to obtain how $\mathcal{H}_{MN}$ and $J_{M}$ transform. Comparing starting and T-dualized generalized metric we will be able to read off how background fields change under T-duality.
	
	\section{Type II superstring, coordinate dependent RR field and dual theories}
	
	We will begin with introduction of type II string theory action in pure spinor formulation \cite{pure spinor formalism papers 1,pure spinor formalism papers 2,pure spinor formalism papers 3,pure spinor formalism papers 4}, along with the choice of background fields that we chose to work with. It will be evident that in this theory we have two sets of coordinates, both bosonic and fermionic ones. We will then present process for obtaining T-dual theory. Instead of performing T-dualization first along bosonic and then fermionic coordinates or vice-versa, as has been done in \cite{Nikolic Obric 3}, we will perform both T-dualizations simultaneously. Since bosonic and fermionic T-dualizations commute \cite{Nikolic Obric 3}, we decided to do both T-dualizations at the same time for two reasons, first it is faster and second it gives a novel presentation of the same final result given in paper.
	
	\subsection{Pure spinor action of type II superstring theory}
	
	Superstring theories are defined in superspace that is spanned by bosonic coordinates $x^\mu$ $(\mu = 0, 1,...9)$ and two fermionic ones $\theta^\alpha$, $\bar{\theta}^\alpha$ $(\alpha = 1,2,...16)$ which have $16$ independent components each \cite{book1,book2,book3,book4,book5}. Pure spinor formulation of type II superstring allows us to write action with flat background that is quadratic in these variables
	
	\begin{equation} \label{S_0 action}
		S_0 = \int_{\Sigma}d^2 \xi \left( \frac{k}{2} \eta_{ \mu \nu } \partial_m x^\mu \partial_n x^\nu \eta^{m n} - \pi_\alpha \partial_- \theta^\alpha + \partial_+ \bar{\theta}^\alpha \bar{\pi}_\alpha \right) 
		+S_\lambda +S_{ \bar{\lambda} }.
	\end{equation}
	In this action, integration is done over a world-sheet $\Sigma$ which is parametrized by coordinates $\xi^m$. Parameter $m$ takes values $m=0,1$ with meaning that $\xi^0 =\tau$ and $\xi^1 = \sigma$, where $\tau$ is time parameter and $\sigma$ is space parameter along the string. Through this paper we will work in world-sheet light-cone coordinates which are defined as $\xi^\pm = \frac{1}{2}(\tau \pm \sigma)$, while their partial derivatives given as $\partial_\pm = \partial_\tau \pm \partial_\sigma$. Canonically conjugated momenta of fermionic coordinates are denoted by $\pi_\alpha$ and $\bar{\pi}_\alpha$ respectively. Terms given by $S_\lambda$ and $S_{ \bar{\lambda}}$ represent free field actions for pure spinors
	
	\begin{equation}
		S_\lambda = \int_{\Sigma}d^2 \xi \omega_\alpha \partial_- \lambda^\alpha , \qquad  S_{\bar{\lambda}} = \int_{\Sigma}d^2 \xi \bar{\omega}_\alpha \partial_+ \bar{\lambda}^\alpha.
	\end{equation}
	Here, $\lambda^\alpha$ and $\bar{\lambda}^\alpha$ are pure spinors while $\omega_\alpha$ and $\bar{\omega}_\alpha$ are their canonically conjugated momenta. Pure spinors satisfy pure spinor constraints
	
	\begin{equation}
		\lambda^\alpha (\Gamma^\mu)_{\alpha \beta} \lambda^\beta =  \bar{\lambda}^\alpha (\Gamma^\mu)_{\alpha \beta} \bar{\lambda}^\beta = 0 .
	\end{equation}
	
	All interactions to the flat background fields are obtained by adding an integrated vertex operator \cite{Vertex operators} for massless type II superstring to the $S_0$ action
	\begin{align}\label{eq:dejstvo}
		S=S_0 + V_{SG}, \qquad
		V_{SG} =  \int_{\Sigma}d^2 \xi (X^T)^M A_{MN} \bar{X}^N.
	\end{align} 
	Matrix $A_{MN}$ is made up of physical superfields, their curvatures as well as auxiliary fields that are composed of physical ones. In general, all fields in $A_{MN}$ depend on both bosonic and fermionic coordinates. In this paper, we will work with all physical superfields being constant, except RR field strength, where we will take infinitesimal coordinate dependence. This choice of fields gives us following $A_{MN}$ matrix
	
	\begin{equation}
		A_{MN} = \begin{bmatrix}
			0 & 0 & 0 & 0 \\
			0 & k(\frac{1}{2}g_{\mu \nu} + B_{\mu \nu}) & \bar{\Psi}_\mu^\beta & 0\\
			0 & -\Psi_\nu^\alpha & \frac{2}{k}(f^{\alpha\beta} + C_\rho^{\alpha\beta} x^\rho)& 0\\
			0 & 0 & 0 & 0
		\end{bmatrix}.
	\end{equation}
	Here, $g_{\mu\nu}$ is symmetric tensor, $B_{\mu\nu}$ is antisymmetric Kalb-
	Ramon field, $\Psi_\mu^\alpha$ and $\bar{\Psi}_\mu^\alpha$ are Majorana-Weyl gravitino fields, while RR field is given by $\frac{2}{k}(f^{\alpha\beta} + C_\rho^{\alpha\beta} x^\rho) = \frac{2}{k}F^{\alpha\beta}$. Constants  $f^{\alpha\beta}$ and $C_\rho^{\alpha\beta}$ are antisymmetric under the exchange of spinor indices. Additionally, we assume that $C_\rho^{\alpha\beta}$ is infinitesimal. Dilaton field $\Phi$ is also constant and factor $e^\Phi$ is incorporated in RR field.
	
	Vectors $X^M$ and $\bar{X}^M$ are composed of partial derivatives of bosonic and fermionic coordinates, their canonical momenta and pure spinors. In these vectors, we neglect all terms that are non linear in fermionic coordinates which leads us to the following form for $X^M$ and $\bar{X}^M$
	
	\begin{equation}
		X^M = \left(\begin{matrix}
			\partial_+ \theta^\alpha\\
			\partial_+ x^\mu\\
			\pi_\alpha\\
			\frac{1}{2} N_+^{\mu \nu}
		\end{matrix} \right), 
		\  \bar{X}^M = \left( \begin{matrix}
			\partial_- \bar{\theta}^\alpha\\
			\partial_- x^\mu\\
			\bar{\pi}_\alpha\\
			\frac{1}{2} \bar{N}_-^{\mu \nu}
		\end{matrix} \right).
	\end{equation}
	Pure spinors are encoded in quantities $N_+^{\mu\nu}$ and $\bar{N}_-^{\mu\nu}$ as
	\begin{equation}
		N_+^{\mu \nu} = \frac{1}{2} \omega_\alpha {( \Gamma^{[\mu\nu]}
			)^\alpha}_\beta \lambda ^\beta, \quad \bar{N}_-^{\mu\nu} = \frac{1}{2} \bar{\omega}_\alpha {(  \Gamma^{ [\mu\nu ]  }     )^\alpha}_\beta \bar{\lambda}^\beta.
	\end{equation}
	Inserting this choice of background fields into the action (\ref{eq:dejstvo}),  neglecting pure spinor terms because they are decoupled from the rest and integrating out fermionic momenta $\pi_\alpha$ and $\bar{\pi}_\alpha$ we get
	\begin{align} \label{Action final S}
		S       =    
		k    \int_{\Sigma}    d^2    \xi      
		\left[     \Pi_{ +\mu \nu }   \partial_+     x^\mu    \partial_-   x^\nu
		+     \frac{1}{2}      (  \partial_+  \bar{ \theta }^\alpha  +   \partial_+   x^\mu   \bar{ \Psi }_\mu^\alpha     )
		\left( F^{-1}  (x)   \right)_{ \alpha\beta }
		(    \partial_-    \theta^\beta      + \Psi_\nu^\beta      \partial_-  x^\nu         )
		\right] .  
	\end{align}
	Here we introduced two new tensors,
	\begin{equation}
		\Pi_{ \pm \mu \nu } = B_{\mu \nu} \pm \frac{1}{2} G_{\mu \nu}, \qquad G_{\mu\nu} = \eta_{\mu\nu} + g_{\mu\nu},
	\end{equation}
	\begin{equation}
		(F^{-1}(x))_{\alpha\beta}=( f^{ -1 } )_{ \alpha\beta }  - ( f^{ -1 } )_{ \alpha\alpha_1 }   C_\rho^{\alpha_1 \beta_1}    x^\rho   ( f^{ -1 } )_{ \beta_1\beta }.
	\end{equation} 
	Antisymmetric tensor $(F^{-1}(x))_{\alpha\beta}$ is an inverse of RR tensor $F^{\alpha\beta}$ in the first order in $C_\mu^{\alpha\beta}$.
	
	\subsection{Fermionic and Bosonic T-dualization}
	Having obtained starting action (\ref{Action final S}), our next task is to perform T-dualization. Unlike in paper \cite{Nikolic Obric 3}, where T-duality has been performed for bosonic and fermionic coordinates in separate steps, here we will perform both T-dualizations at the same time. Method for obtaining T-dual theory will be generalized Buscher procedure \cite{T-duality procedure 1,T-duality procedure 2,Lj. B. S. T-dualizacija 1,Generalized Buscher procedure}, which can be applied when we have coordinate dependent background fields. 
	
	Before we can start with Buscher procedure, we notice that action (\ref{Action final S}) does not contain terms that are proportional to $\partial_-\bar{ \theta }^\alpha$ and $\partial_+\theta^\alpha$. This means that we posses following local symmetry
	
	\begin{equation}
		\delta \theta^\alpha = \epsilon^\alpha(\sigma^+), \quad \delta \bar{ \theta }^\alpha = \bar{\epsilon}^\alpha (\sigma^-), \quad (\sigma^\pm = \tau \pm \sigma).
	\end{equation}
	This symmetry has to be fixed in order to perform T-duality. We will do this with BRST formalism, where we have following corresponding BRST transformations
	
	\begin{equation}
		s \theta^\alpha = c^\alpha(\sigma^+), \qquad s \bar{ \theta }^\alpha = \bar{c}^\alpha (\sigma^-).
	\end{equation}
	Here, $c^\alpha$ and $\bar{c}^\alpha$ are ghost fields that correspond to gauge parameters $\epsilon^\alpha$ and $\bar{\epsilon}^\alpha$ respectively, while $s$ is BRST nilpotent operator. These ghost fields are accompanied by following BRST transformation
	\begin{equation}
		sC_\alpha = b_{+\alpha}, \quad s\bar{C}_\alpha = \bar{b}_{-\alpha}, \quad sb_{+\alpha} = 0, \quad s\bar{b}_{-\alpha} = 0.
	\end{equation}
	where $\bar{C}_\alpha$ and $C_\alpha$ are anti-ghosts, $b_{+\alpha}$ and $\bar{b}_{-\alpha}$ are Nakanishi-Lautrup auxiliary fields.
	We fix the gauge symmety with following gauge fermion \cite{Fermionic T-duality procedure}
	\begin{equation}
		\Psi = \frac{k}{2} \int_{\Sigma} d^2\xi \Big[ \bar{C}_\alpha \Big( \partial_+ \theta^\alpha + \frac{1}{2}\alpha^{\alpha \beta} b_{+ \beta}  \Big) + \Big( \partial_- \bar{ \theta }^\alpha + \frac{1}{2} \bar{b}_{- \beta} \alpha^{\beta \alpha}  \Big) C_\alpha
		\Big],
	\end{equation}
	where $\alpha^{\alpha \beta}$ is arbitrary invertible matrix .

	Applying BRST transformation to gauge fermion we obtain  gauge fixed action and Fadeev-Popov action
	
	\begin{align}
		S_{gf} &= \frac{k}{2} \int_{\Sigma} d^2 \xi \Big[
		\bar{b}_{-\alpha} \partial_+ \theta^\alpha + \partial_- \bar{ \theta }^\alpha b_{+ \alpha}  + \bar{b}_\alpha \alpha^{\alpha \beta} b_{+\beta}
		\Big], \\
		S_{F-P} &= \frac{k}{2} \int_{\Sigma} d^2 \xi \Big[
		\bar{C}_\alpha \partial_+ c^\alpha + (\partial_- \bar{c}^\alpha) C_\alpha
		\Big].
	\end{align}
	Fadeev-Popov term is decoupled from the actions (\ref{Action final S}) and from now on it will be ignored. Gauge fixing term contains auxiliary fields $\bar{b}_{- \alpha}$ and $b_{+\alpha}$ that can be removed with equations of motion
	
	\begin{equation}
		\bar{b}_{- \alpha} = - \partial_- \bar{ \theta }^\beta (\alpha^{-1})_{\beta \alpha}, \qquad b_{+ \alpha} = - (\alpha^{-1})_{\alpha \beta} \partial_+\theta^\beta,
	\end{equation}
	giving us
	
	\begin{equation} \label{gauge fixing term}
		S_{gf} = -\frac{k}{2} \int_{\Sigma} d^2 \xi \partial_-\bar{ \theta }^\alpha (\alpha^{-1})_{\alpha\beta} \partial_+\theta^\beta.
	\end{equation}
	Adding this term to the (\ref{Action final S}), we obtain action that can be dualized,
	\begin{align}
		S       =  \nonumber  
		k    \int_{\Sigma}    d^2    \xi      
		\Big[\Big. &\Pi_{ +\mu \nu }   \partial_+     x^\mu    \partial_-   x^\nu
		+     \frac{1}{2}      (  \partial_+  \bar{ \theta }^\alpha  +   \partial_+   x^\mu   \bar{ \Psi }_\mu^\alpha     )
		\left( F^{-1}  (x)   \right)_{ \alpha\beta }
		(    \partial_-    \theta^\beta      + \Psi_\nu^\beta      \partial_-  x^\nu         ) \\
		&-\frac{1}{2}\partial_-\bar{ \theta }^\alpha (\alpha^{-1})_{\alpha\beta} \partial_+\theta^\beta \Big.\Big] \label{Action final for tdualization}.
	\end{align}

	\subsection{Buscher procedure}
	
	Buscher procedure utilizes symmetries of the action in order to obtain T-dual theory. T-duality for both fermionic and bosonic coordinates follows the same procedure \cite{Lj. B. S. T-dualizacija 1,Fermionic T-duality 2,Fermionic T-duality 3,Fermionic T-duality 4}. We localize translational symmetry and introduce covariant derivatives. When coordinate dependent background fields are present, introduction of invariant coordinates is also needed. Following this, we eliminate additional degrees of freedom by introducing Lagrange multipliers to the action and gauge fix the symmetry. By finding equations of motion gauge fields and inserting obtained expressions back into action we get T-dual theory.
	
	Since action (\ref{Action final for tdualization}) is invariant under global translations of both bosonic and fermionic coordinates, we will localize this symmetry by replacing partial derivatives with covariant ones
	
	\begin{alignat}{2}
		&\partial_\pm x^\mu &&\Rightarrow       D_\pm x^\mu  = \partial_\pm x^\mu + v_\pm^\mu\\
		&\partial_\pm \theta^\alpha     &&\Rightarrow       D_\pm \theta^\alpha = \partial_\pm \theta^\alpha + u_\pm^\alpha, \\ 
		&\partial_\pm \bar{ \theta }^\alpha     &&\Rightarrow       D_\pm \bar{ \theta }^\alpha = \partial_\pm \bar{ \theta }^\alpha + \bar{u}_\pm^\alpha.
	\end{alignat}
	Gauge fields $v_\pm^\mu$, $u_\pm^\alpha$ and $\bar{u}_\pm^\alpha$ introduce additional degrees of freedom that can be eliminated by adding following term to the action (\ref{Action final for tdualization})
	\begin{equation}
		S_{add} = \frac{k}{2}    \int_{\Sigma}       d^2       \xi          \left[ v^\mu_+ \partial_-y_\mu - v_-^\mu \partial_+ y_\mu + \bar{z}_\alpha (\partial_+ u_-^\alpha - \partial_- u_+^\alpha)  + (\partial_+ \bar{u}_-^\alpha - \partial_-\bar{u}_+^\alpha)z_\alpha
		\right],
	\end{equation}
	where $y_\mu$, $z_\alpha$ and $\bar{z}_\alpha$ are Lagrange multipliers.
	
	Since RR field depends on bosonic coordinate,  invariant coordinate are introduced
	\begin{equation}
		x^\mu                 \Rightarrow       x^\mu_{inv}=\int_P d\xi^m D_m x^\mu=x^\mu(\xi)-x^\mu(\xi_0)+\Delta V^\mu \, ,    \Delta V^\mu=\int_{P} d { \xi }^m v_m^\rho (\xi)\label{V expresion}.
	\end{equation}
	Here path $P$ over which we integrate is arbitrary and we chose to take $\xi_0$ such that $x(\xi_0) = 0$.
	
	Next step is to gauge fix this local symmetry, we do this by setting $x^\mu$, $\theta^\alpha$ and $\bar{ \theta }^\alpha$ to constants. This leaves us with following 
	\begin{alignat}{2}
		D_\pm x^\mu  \Rightarrow   v_\pm^\mu, \quad
		D_\pm \theta^\alpha \Rightarrow   u_\pm^\alpha, \quad
		D_\pm \bar{ \theta }^\alpha \Rightarrow   \bar{u}_\pm^\alpha, \quad
		x^\mu_{inv}\Rightarrow \Delta V^\mu.
	\end{alignat}
	Inserting these changes into action (\ref{Action final for tdualization}) we are left with
	\begin{align}
		S       =  \nonumber  
		k    \int_{\Sigma}    d^2    \xi      
		\Big[\Big. &\Pi_{ +\mu \nu }   v_+^\mu    v_-^\nu
		+     \frac{1}{2}      (  \bar{ u }_+^\alpha  +   v_+^\mu  \bar{ \Psi }_\mu^\alpha     )
		\left( F^{-1}  (\Delta V)   \right)_{ \alpha\beta }
		(    u_-^\beta      + \Psi_\nu^\beta     v_-^\nu        ) -\frac{1}{2}\bar{ u }_-^\alpha (\alpha^{-1})_{\alpha\beta} u_+^\beta\\
		&+\frac{1}{2}v^\mu_+ \partial_-y_\mu - \frac{1}{2}v_-^\mu \partial_+ y_\mu + \frac{1}{2}\bar{z}_\alpha (\partial_+ u_-^\alpha - \partial_- u_+^\alpha)  + \frac{1}{2}(\partial_+ \bar{u}_-^\alpha - \partial_-\bar{u}_+^\alpha)z_\alpha \Big.\Big] .\label{GF action}
	\end{align}
	Varying this action with respect to Lagrange multipliers we obtain following equations of motion
	\begin{alignat}{2}
		&\partial_- v_+^\mu - \partial_+ v_-^\mu = 0\quad &&\Rightarrow \quad v_\pm^\mu = \partial_\pm x^\mu, \label{iz1}\\
		&\partial_+ u_-^\alpha - \partial_- u_+^\alpha = 0\quad &&\Rightarrow \quad u_\pm^\alpha = \partial_\pm \theta^\alpha,\\
		&\partial_+ \bar{u}_-^\alpha - \partial_-\bar{u}_+^\alpha = 0 \quad &&\Rightarrow \quad \bar{ u }_\pm^\alpha = \partial_\pm \bar{ \theta }^\alpha,\\
		&\Delta V^\mu &&\Rightarrow \quad \Delta x^\mu \label{iz2}.
	\end{alignat}
	Returning these equations of motion into (\ref{GF action}) we obtain starting action (\ref{Action final for tdualization})
	Varying with respect to gauge fields $v_\pm^\mu$, $u_\pm^\alpha$ and $\bar{u}_\pm^\alpha$ we obtain
	\begin{alignat}{2}
		&\bar{\Pi}_{ +\mu \nu }v_-^\nu +\frac{1}{2} \bar{ \Psi }_\mu^\alpha F^{-1}(\Delta V)_{\alpha\beta}u_-^\beta + \frac{1}{2} \partial_- y_\mu - \beta_\mu^+ &&= 0, \label{1}\\
		&\bar{\Pi}_{+\nu\mu} v_+^\nu + \frac{1}{2} \bar{ u }_+^\alpha F^{-1}(\Delta V)_{\alpha\beta} \Psi_\mu^\beta - \frac{1}{2} \partial_+ y_\mu  - \beta_\mu^- &&= 0, \label{2}  \\
		&F^{-1}(\Delta V)_{\alpha\beta} \left(u_-^\beta + \Psi_\mu^\beta v_-^\mu \right)   + \partial_- z_\alpha &&= 0,\label{3} \\
		&\left(\alpha^{-1}\right)_{\alpha\beta}u_+^\beta + \partial_+ z_\alpha &&= 0, \label{4}\\ 
		&\left(\bar{ u }_+^\beta + v_+^\mu \bar{ \Psi }_\mu^\beta \right) F^{-1}(\Delta V)_{\beta\alpha} - \partial_+ \bar{z}_\alpha &&= 0, \label{5}\\
		&\bar{ u }_-^\beta \left(\alpha^{-1}\right)_{\beta\alpha} - \partial_- \bar{z}_\alpha &&=0, \label{6}
	\end{alignat}
	where tensor $\bar{\Pi}_{+\mu\nu}$ that appears in the equations of motion decomposes in the following way
	\begin{equation}
		\bar{\Pi}_{\pm \mu\nu} =\bar{B}_{\mu\nu} \pm \frac{1}{2} G_{\mu\nu} = \Pi_{ \pm \mu \nu } + \frac{1}{2}\bar{ \Psi }_\mu^\alpha \left( F^{-1}  ( x)   \right)_{ \alpha\beta }\Psi_\nu^\beta.
	\end{equation}
	$\bar{B}_{\mu\nu}$ is called "improved Kalb-Ramond field".

	Functions $\beta_\mu^\pm$ are obtained by varying coordinate dependent RR field with respect to $v^\mu_\pm$. Detailed process for obtaining them is given in paper \cite{Nikolic Obric 1}, here we will only present them as
	\begin{alignat}{2}
		&\beta_\mu^+ &&= -\frac{1}{2} (\bar{U}^\alpha + V^\rho \bar{ \Psi }_\rho^\alpha) \left(f^{-1} C f^{-1}\right)_{\mu\alpha\beta} (u_-^\beta + \Psi_\nu^\beta v_-^\nu ),\\
		&\beta_\mu^- &&= - \frac{1}{2} ( \bar{ u }_-^\alpha  + v_+^\rho \bar{ \Psi }_\rho^\alpha ) \left(f^{-1} C f^{-1}\right)_{\mu\alpha\beta} (U^\beta + \Psi_\nu^\beta v_-^\nu).
	\end{alignat}
	Let us denote $( f^{ -1 } )_{ \alpha\alpha_1 }   C_\mu^{\alpha_1 \beta_1}      ( f^{ -1 } )_{ \beta_1\beta}$ as $\left(f^{-1} C f^{-1}\right)_{\mu\alpha\beta}$. Terms $V^\mu$, $U^\alpha$ and $\bar{U}^\alpha$ come from the fact that $\partial_\pm V^\mu = v_\pm^\mu$. This in addition to the fact that we have antysimetric RR field allows us to transfer partial derivative from $v_\pm^\mu$ to $\Delta V$ that appears in RR field.

	From equations of motion (\ref{1}) - (\ref{6}) it is straightforward to obtain following expressions for gauge fields
	\begin{alignat}{2}
		&v_-^\mu &&= \frac{1}{2} \Theta_-^{\mu\nu} \Big( \bar{ \Psi }_\nu^\alpha + (\bar{U}^\beta + V^\rho \bar{ \Psi }_\rho^\beta ) {(f^{-1} C)_{\nu\beta}}^\alpha   \Big) \partial_- z_\alpha - \frac{1}{2} \Theta_-^{\mu\nu} \partial_- y_\nu, \label{t1}\\
		&v_+^\mu &&= -\frac{1}{2} \partial_+ \bar{z}_\alpha \Big( \Psi_\nu^\alpha + {{(C f^{-1})_\mu}^\alpha}_\beta  ( U^\beta + \Psi_\rho^\beta V^\rho )    \Big) \Theta_-^{\nu\mu} + \frac{1}{2} \partial_+ y_\nu \Theta_-^{\nu\mu}, \\
		&u_-^\alpha &&= - \Big( F(\Delta V) ^{\alpha\beta } + \frac{1}{2} \Psi_\mu^\alpha \Theta_-^{\mu\nu}\Big[ \bar{ \Psi }_\nu^\beta +  (\bar{U}^\delta + V^\rho \bar{ \Psi }_\rho ^\delta ) {(f^{-1}C)_{\nu\delta}}^\beta\Big] \Big) \partial_- z_\beta + \frac{1}{2}\Psi_\mu^\alpha \Theta_-^{\mu\nu} \partial_-y_\mu ,\\
		&u_+^\alpha &&= \alpha^{\alpha\beta} \partial_+ z_\beta,\\
		&\bar{ u }_+^\alpha &&= \partial_+ \bar{z}_\beta \Big(  F(\Delta V) ^{\beta \alpha}   + \frac{1}{2}\Big[  \Psi_\mu^\beta + {{(C f^{-1})_\mu}^\beta }_\delta (U^\delta  + \Psi_\rho^\delta V^\rho )  \Big] \Theta_-^{\mu\nu} \bar{ \Psi }_\nu^\alpha   \Big) + \frac{1}{2} \bar{ \Psi }_\mu^\alpha \Theta_-^{\mu\nu} \partial_-y_\nu ,\\
		&\bar{u}_-^\alpha &&= \partial_-\bar{z}_\beta \alpha^{\beta\alpha}. \label{t6}
	\end{alignat}
	We utilized shorthand notation for ${(f^{-1}C)_{\mu\alpha}}^\beta =(f^{-1})_{\alpha\alpha_1}C_\mu^{\alpha_1\beta}$ and ${{(Cf^{-1})_\mu}^\alpha}_\beta = C_\mu^{\alpha\beta_1}(f^{-1})_{\beta_1\beta}$. Tensor $\Theta_-^{\mu\nu}$ is  an inverse of tensor $\Pi_{ +\mu \nu }$ with following properties
	\begin{alignat}{2}
		&\Theta_\mp^{\mu\nu} \Pi_{ \pm \nu \rho } = \delta^\mu_\rho, \\
		&\Theta_\pm^{\mu\nu} = -4(G_E^{-1} \Pi_\pm G^{-1} )^{\mu\nu} = -4 G_E^{\mu\mu_1} B_{\mu_1 \nu_1} G^{\nu_1 \nu} \mp 2 G_E^{\mu\nu},\label{decomposition}\\
		&G_{E\mu\nu} = G_{\mu\nu} -4 (BG^{-1}B)_{\mu\nu}.
	\end{alignat}
	Tensor $G_{E\mu\nu}$ is known in open string theory as effective metric.
	
	Inserting equations (\ref{t1}) - (\ref{t6}) into gauge fixed action (\ref{GF action}) and neglecting all terms that are second order, or higher, in $C_\mu^{\alpha\beta}$ we are left with T-dual action
	\begin{align}
		\begin{gathered} \label{full action dual}
			{}^{\star}S =k \int_{\Sigma} d^2\xi \Big[\Big.\frac{1}{4} \Theta_-^{\mu\nu} \partial_+y_\mu \partial_-y_\nu - \frac{1}{4}\partial_+y_\mu \Theta_-^{\mu\nu} \bar{ \Psi }_\nu^\alpha \partial_- z_\alpha    -\frac{1}{4}\partial_+\bar{z}_\alpha \Psi_\mu^\alpha \Theta_-^{\mu\nu} \partial_-y_\nu\\
			\begin{aligned}
				+\frac{1}{2}\partial_+ \bar{z}_\alpha  \Big( F^{\alpha \beta} \text{\small $( V^{(0)} )$}  + \frac{1}{2} \Psi_\mu^\alpha \Theta_-^{\mu \nu} \bar{ \Psi }_\nu^\beta\Big) \partial_- z_\beta - \frac{1}{2} \partial_-\bar{z}_\alpha (\alpha)^{\alpha\beta} \partial_+z_\beta \Big.\Big].
			\end{aligned}
		\end{gathered}
	\end{align}
	$ V^{(0)} $ appearing in the action is the first order approximation of expression for $\Delta V$ when we substitute $v_\pm^\mu$, it is given as
	\begin{equation}
		V^{(0)\mu} = \frac{1}{2} \int_{P} d\xi^+ (\partial_+ y_\nu  - \partial_+ \bar{z}_\alpha  \Psi_\nu^\alpha   )  \Theta_-^{\nu\mu} + \frac{1}{2}  \int_{P} d\xi^- \Theta_-^{\mu\nu}(\bar{ \Psi }_\nu^\alpha \partial_- z_\alpha - \partial_- y_\nu).
	\end{equation}
	In equation (\ref{full action dual}), ${}^\star$ denotes full T-dualization of the action.

	\section{Double space formulation of T-dualization}
	The main idea of double space approach for T-duality is to expand superspace spanned by coordinates $x^\mu$, $\theta^\alpha$ and $\bar{ \theta }^\alpha$ with their T-dual counterparts. In double space T-duality is represented as a permutation of the coordinates \cite{dd9,dd10,dspace 1,dspace 2}. In order to represent T-duality in double space, we need to find inverse T-dual transformations. Then we will transcribe starting transformations and their inverse in more suitable form.
	\subsection{Inverse T-dual transformation laws}
	
	Inverse T-dual transformation laws can be obtained from equations (\ref{1}) - (\ref{6}), where we substitute solutions from equations (\ref{iz1}) - (\ref{iz2}).
	

	\begin{alignat}{2}
		\partial_- y_\mu = &-2\bar{\Pi}_{+\mu\nu} \partial_- x^\nu -  \bar{ \Psi }_\mu^\alpha \left( F^{-1}  ( x)   \right)_{ \alpha\beta } \partial_- \theta^\beta \nonumber \\ 
		&-  (\bar{ \theta }^\alpha   + x^\rho \bar{ \Psi }_\rho^\alpha              ) ( f^{-1} C f^{-1}   )_{\mu\alpha\beta}\Big[ \Psi_\nu^\beta \partial_- x^\nu +
		 \partial_- \theta^\beta \Big]\label{zi1}, \\
		\partial_+ y_\mu = &- 2\bar{\Pi}_{-\mu\nu} \partial_+ x^\nu -  \Psi_\mu^\alpha \left( F^{-1}  ( x)   \right)_{ \alpha\beta } \partial_+ \bar{ \theta }^\beta \nonumber \\
		&-(\theta^\alpha + \Psi_\rho^\alpha x^\rho   ) ( f^{-1} C f^{-1}   )_{\mu\alpha\beta} \Big[\bar{ \Psi }_\nu^\beta  \partial_+ x^\nu + \partial_+ \bar{ \theta }^\beta\Big] \label{zi2},\\
		\partial_- z_\alpha = &- \left( F^{-1}  ( x)   \right)_{ \alpha\beta } \Big[ \partial_- \theta^\beta + \Psi_\mu^\beta \partial_- x^\mu    \Big],\\
		\partial_+ z_\alpha = &-\left(\alpha^{-1}\right)_{\alpha\beta} \partial_+ \theta^\beta,\\
		\partial_+ \bar{z}_\alpha = &\left( F^{-1}  ( x)   \right)_{ \alpha\beta } \Big[ \partial_+ \bar{ \theta }^\beta + \Psi_\mu^\beta \partial_+x^\mu    \Big],\\
		\partial_- \bar{z}_\alpha = &\left(\alpha^{-1}\right)_{\alpha\beta}^T \partial_- \bar{ \theta }^\beta.
	\end{alignat}


	We will now do the same thing for T-dual transformation laws, we will substitute (\ref{iz1}) - (\ref{iz2} into (\ref{t1}) - (\ref{t6}) while utilizing newly defined fields where needed. With this in mind T-dual transformations take following shape
	
	\begin{alignat}{2}
		&\partial_- x^\mu &&= -\frac{1}{2} \Theta_-^{\mu\nu}\Big[ \partial_- y_\nu -  \bar{ \Psi }_\nu^\alpha \partial_- z_\alpha\Big] 
		+ \frac{1}{2} \Theta_-^{\mu\nu} (\bar{ \theta }^\beta + x^\rho \bar{ \Psi }_\rho^\beta  ) {( f^{-1} C   )_{\mu\beta}}^\alpha \partial_- z_\alpha, \label{z1}\\
		&\partial_+ x^\mu &&= -\frac{1}{2}  \Theta_+^{\mu\nu} \Big[ \partial_+ y_\nu - \Psi_\nu^\alpha \partial_+ \bar{z}_\alpha      \Big]
		+\frac{1}{2}  \Theta_+^{\mu\nu} (  \theta^\beta + \Psi_\rho^\beta x^\rho  ) {( f^{-1} C   )_{\mu\beta}}^\alpha \partial_+ \bar{z}_\alpha,     \label{z2}\\
		&\partial_- \theta^\alpha &&= \frac{1}{2} \Psi_\mu^\alpha \Theta_-^{\mu\nu} \partial_- y_\nu -  \bar{F}(x)^{\alpha\beta} \partial_- z_\beta
		-\frac{1}{2} \Psi_\mu^\alpha \Theta_-^{\mu\nu}  (\bar{ \theta }^\delta + x^\rho \bar{ \Psi }_\rho^\delta    ) {(f^{-1} C)_{\nu\delta}} ^\beta   \partial_- z_\beta       ,\\
		&\partial_+ \theta^\alpha &&= \alpha^{\alpha\beta} \partial_+ z_\beta,\\
		&\partial_+ \bar{ \theta }^\alpha &&= \frac{1}{2} \bar{ \Psi }_\mu^\alpha \Theta_+^{\mu\nu} \partial_+ y_\nu - \bar{F}(x)^{\alpha\beta} \partial_+ \bar{z}_\beta
		 -  \frac{1}{2}   \bar{ \Psi }_\mu^\alpha  \Theta_+^{\mu\nu}  (\theta^\delta + \Psi_\rho^\delta x^\rho){( f^{-1}C)_{\nu\delta}}^\beta  \partial_+ \bar{z}_\beta              ,\\
		&\partial_- \bar{ \theta }^\alpha &&= (\alpha^T)^{\alpha\beta} \partial_- \bar{z}_\beta.
	\end{alignat}
	Here we introduced two new field called "improved RR field". Improved RR field is given by
	\begin{alignat}{2}
		&\bar{F}(x)^{\alpha\beta} &&= F(x)^{\alpha\beta} + \frac{1}{2} \Psi_\mu^\alpha \Theta_-^{\mu\nu}  \bar{ \Psi }_\nu^\beta.
	\end{alignat}

	\subsection{Transformation laws adapted for double space}

	T-dual transformation laws and their inverse need to be transcribed in appropriate form before we can utilize them in double space formulation. This is done by decomposing $\bar{\Pi}_{\pm \mu \nu}$ into its components which are improved Kalb-Ramond field and metric tensor. We do the same thing with tensors $\Theta_\pm^{\mu\nu}$ which decomposes as (\ref{decomposition}). This needs to be done only for equations (\ref{zi1}). (\ref{zi2}), (\ref{z1}) and (\ref{z2}). Transcribing these equations with decomposed fields $\bar{\Pi}$ and $\Theta$, we have that equations (\ref{zi1}). (\ref{zi2}) reduce to
	
	\begin{alignat}{2}
		-\partial_- x^\mu = & G^{\mu\nu} \partial_- y_\nu + 2 G^{\mu\rho} \ \bar{B}_{\rho\nu} \partial_- x^\nu + G^{\mu\nu} \bar{ \Psi }_\nu^\alpha \left( F^{-1}  ( x)   \right)_{ \alpha\beta } \partial_- \theta^\beta\nonumber \\
		  &+   G^{\mu\nu} (\bar{ \theta }^\alpha   + x^{\rho_1} \bar{ \Psi }_{\rho_1}^\alpha              ) ( f^{-1} C f^{-1}   )_{\nu\alpha\beta}\Big( \Psi_{\rho_2}^\beta \partial_- x^{\rho_2} +
		\partial_- \theta^\beta \Big),\\ 
		\partial_+ x^\mu = & G^{\mu\nu} \partial_+ y_\nu + 2 G^{\mu\rho} \ \bar{B}_{\rho\nu} \partial_+ x^\nu + G^{\mu\nu}  \Psi_\nu^\alpha \left( F^{-1}  ( x)   \right)_{ \alpha\beta } \partial_+ \bar{ \theta }^\beta \nonumber \\
		& + G^{\mu\nu} (\theta^\alpha + \Psi_{\rho_1}^\alpha x^{\rho_1}   ) ( f^{-1} C f^{-1}   )_{\nu\alpha\beta} \Big(\bar{ \Psi }_{\rho_2}^\beta  \partial_+ x^{\rho_2} + \partial_+ \bar{ \theta }^\beta\Big).
	\end{alignat}
	
	While equations (\ref{z1}) and (\ref{z2}) reduce to
	
	\begin{alignat}{2}
		-\partial_- y_\mu =& G_{E\mu\nu} \partial_- x^\nu - 2 B_{\mu\rho}G^{\rho\nu} \partial_- y_\nu + 2 {(\Pi_- G^{-1})_\mu}^\nu  \bar{ \Psi }_\nu^\alpha \partial_- z_\alpha\nonumber \\ 
		&+2 {(\Pi_- G^{-1})_\mu}^\nu   (\bar{ \theta }^\beta + x^\rho \bar{ \Psi }_\rho^\beta  ) {( f^{-1} C   )_{\nu\beta}}^\alpha           \partial_- z_\alpha, \\
		\partial_+ y_\mu  =& G_{E\mu\nu} \partial_+ x^\nu - 2 B_{\mu\rho} G^{\rho\nu} \partial_+ y_\nu + 2 {(\Pi_+ G^{-1})_\mu}^\nu  \Psi_\nu^\alpha \partial_+ \bar{z}_\alpha \nonumber \\
		 &+2 {(\Pi_+ G^{-1})_\mu}^\nu (  \theta^\beta + \Psi_\rho^\beta x^\rho  ) {( f^{-1} C   )_{\nu\beta}}^\alpha \partial_+ \bar{z}_\alpha.
	\end{alignat}
	
	Here we denote $\Pi_{ \pm \mu \rho }G^{\rho\nu}$ as ${(\Pi_\pm G^{-1})_\mu}^\nu$.
	
	Having done this, we separate transformation laws into to chiral sectors. One corresponding to $+$ chirality sector

	\begin{alignat}{2}
		\partial_+ x^\mu = & G^{\mu\nu} \partial_+ y_\nu + 2 G^{\mu\rho} \ \bar{B}_{\rho\nu} \partial_+ x^\nu + G^{\mu\nu}  \Psi_\nu^\alpha \left( F^{-1}  ( x)   \right)_{ \alpha\beta } \partial_+ \bar{ \theta }^\beta \nonumber \\
		& + G^{\mu\nu} (\theta^\alpha + \Psi_{\rho_1}^\alpha x^{\rho_1}   ) ( f^{-1} C f^{-1}   )_{\nu\alpha\beta} \Big(\bar{ \Psi }_{\rho_2}^\beta  \partial_+ x^{\rho_2} + \partial_+ \bar{ \theta }^\beta\Big),\\
		\partial_+ \theta^\alpha =& \alpha^{\alpha\beta} \partial_+ z_\beta, \\
		\partial_+ \bar{ \theta }^\alpha =& \frac{1}{2} \bar{ \Psi }_\mu^\alpha \Theta_+^{\mu\nu} \partial_+ y_\nu - \bar{F}(x)^{\alpha\beta} \partial_+ \bar{z}_\beta
		-  \frac{1}{2}   \bar{ \Psi }_\mu^\alpha  \Theta_+^{\mu\nu}  (\theta^\delta + \Psi_\rho^\delta x^\rho){( f^{-1}C)_{\nu\delta}}^\beta  \partial_+ \bar{z}_\beta              ,\\
		\partial_+ y_\mu  =& G_{E\mu\nu} \partial_+ x^\nu - 2 B_{\mu\rho} G^{\rho\nu} \partial_+ y_\nu + 2 {(\Pi_+ G^{-1})_\mu}^\nu  \Psi_\nu^\alpha \partial_+ \bar{z}_\alpha \nonumber \\
		&+2 {(\Pi_+ G^{-1})_\mu}^\nu (  \theta^\beta + \Psi_\rho^\beta x^\rho  ) {( f^{-1} C   )_{\nu\beta}}^\alpha \partial_+ \bar{z}_\alpha,\\
		\partial_+ z_\alpha =& -\left(\alpha^{-1}\right)_{\alpha\beta} \partial_+ \theta^\beta,\\
		\partial_+ \bar{z}_\alpha =& \left( F^{-1}  ( x)   \right)_{ \alpha\beta } \Big( \partial_+ \bar{ \theta }^\beta + \Psi_\mu^\beta \partial_+x^\mu    \Big).
	\end{alignat}
	
	And other corresponding to $-$ chirality sector
	
	\begin{alignat}{2}
		-\partial_- x^\mu = & G^{\mu\nu} \partial_- y_\nu + 2 G^{\mu\rho} \ \bar{B}_{\rho\nu} \partial_- x^\nu + G^{\mu\nu} \bar{ \Psi }_\nu^\alpha \left( F^{-1}  ( x)   \right)_{ \alpha\beta } \partial_- \theta^\beta\nonumber \\
		&+   G^{\mu\nu} (\bar{ \theta }^\alpha   + x^{\rho_1} \bar{ \Psi }_{\rho_1}^\alpha              ) ( f^{-1} C f^{-1}   )_{\nu\alpha\beta}\Big( \Psi_{\rho_2}^\beta \partial_- x^{\rho_2} +
		\partial_- \theta^\beta \Big),\\ 
		-\partial_- \theta^\alpha =& -\frac{1}{2} \Psi_\mu^\alpha \Theta_-^{\mu\nu} \partial_- y_\nu +  \bar{F}(x)^{\alpha\beta} \partial_- z_\beta
		+\frac{1}{2} \Psi_\mu^\alpha \Theta_-^{\mu\nu}  (\bar{ \theta }^\delta + x^\rho \bar{ \Psi }_\rho^\delta    ) {(f^{-1} C)_{\nu\delta}} ^\beta   \partial_- z_\beta       ,\\
		-\partial_- \bar{ \theta }^\alpha =& -(\alpha^T)^{\alpha\beta} \partial_- \bar{z}_\beta, \\
		-\partial_- y_\mu =& G_{E\mu\nu} \partial_- x^\nu - 2 B_{\mu\rho}G^{\rho\nu} \partial_- y_\nu + 2 {(\Pi_- G^{-1})_\mu}^\nu  \bar{ \Psi }_\nu^\alpha \partial_- z_\alpha\nonumber \\ 
	&+2 {(\Pi_- G^{-1})_\mu}^\nu   (\bar{ \theta }^\beta + x^\rho \bar{ \Psi }_\rho^\beta  ) {( f^{-1} C   )_{\nu\beta}}^\alpha           \partial_- z_\alpha, \\
		-\partial_- z_\alpha =&  \left( F^{-1}  ( x)   \right)_{ \alpha\beta } \Big( \partial_- \theta^\beta + \Psi_\mu^\beta \partial_- x^\nu    \Big),\\
		-\partial_- \bar{z}_\alpha =& - \left(\alpha^{-1}\right)_{\alpha\beta}^T \partial_- \bar{ \theta }^\beta.
	\end{alignat}
	
	With this done we can finally introduce double space coordinates and combine our results into one coherent picture.
	
	\subsection{T-duality in double space}
	
	Double space is spanned by both starting $x^\mu$, $\theta^\alpha$ and $\bar{ \theta }^\alpha$ coordinates as the dual coordinates $y_\mu$, $z_\alpha$ and $\bar{z}_\alpha$. We can represent this set of both types of coordinates as a column vector
	
	\begin{equation}
		Z^A = \left(\  \begin{matrix}
			x^\mu \\
			\theta^\alpha \\
			\bar{ \theta }^\alpha \\
			y_\mu \\
			z_\alpha \\
			\bar{z}_\alpha
		\end{matrix}\ 
		\right).
	\end{equation} 
	Here $A$ is generalized index, it takes both bosonic and fermionic values. 
	
	Double coordinate that has been fully T-dualized can be represented as
	
	\begin{equation}
		{}^\star Z^A = \left(\  \begin{matrix}
			y_\mu \\
			z_\alpha \\
			\bar{z}_\alpha\\
			x^\mu \\
			\theta^\alpha \\
			\bar{ \theta }^\alpha 
		\end{matrix}\ 
		\right).
	\end{equation}
	Here ${}^\star$ denotes full T-dualization, as was the case for the T-dual action.
	
	These two sets of double coordinates are connected by a permutation matrix
	\begin{equation}\label{conection z and z}
		{}^\star Z^A = {T^A}_B Z^B.
	\end{equation} 
	Matrix ${T^A}_B$ is given by
	\begin{equation}
		{T^A}_B = \left( \begin{matrix}
			0 & \mathbbm{1} \\
			\mathbbm{1} & 0 
		\end{matrix}  \right) , \qquad \mathbbm{1} = \left(   \begin{matrix}
			\mathbbm{1}_{10\times10} & 0 & 0 \\
			0 & \mathbbm{1}_{16\times16} & 0 \\
			0 & 0 & \mathbbm{1}_{16\times16}
		\end{matrix}     \right). \label{matrix}
	\end{equation}
	$\mathbbm{1}$ has above given form because we started with $10$ dimensional bosonic spacetime which gives us two times $16$ dimensional space for fermionic coordinates.
	
	Transformation laws for $+$ and $-$ chiral sectors can then be represented as
	\begin{equation} \label{double t law z}
		\pm \Omega_{M N} \partial_\pm Z^N \cong \mathcal{H}_{\pm M N} \partial_\pm Z^N + J_{\pm M},
	\end{equation}
	 $\mathcal{H}_{\pm M N}$ is generalized metric where, while $J_{\pm M}$ is double current. Upper sign corresponds to $+$ and lower sign to $-$ chirality sector. $\Omega_{M N}$ is invariant $SO(d,d)$ $(d=10+16+16)$ metric which is given by
	
	\begin{equation}
		\Omega_{M N} = \left(  \begin{matrix}
			0 & \mathbbm{1} \\
			\mathbbm{1} & 0
		\end{matrix}   \right).
	\end{equation}
	Where $\mathbbm{1}$ is the same as the one from equation (\ref{matrix}). Since we have two chiral sectors we have two generalized metric matrices, namely $\mathcal{H}_\pm$. These matrices have the following form
	
	\begin{alignat}{3}
		&\mathcal{H}_{+ M N} &&= \left(\begin{matrix}
			G_E & 0 & 0 & -2B G^{-1} & 0 & 2 \Pi_+ G^{-1} \Psi \\
			0 & {\ }  -\alpha^{-1} {\ }  & 0 & 0 & 0 & 0 \\
			F^{-1}  ( x)   \Psi & 0 &  F^{-1}  ( x)    & 0 & 0 & 0\\
			2 G^{-1}\bar{B} & 0 & G^{-1}\Psi F^{-1}  ( x)  & G^{-1} & 0 & 0 \\
			0 & 0 & 0 & 0 & {\ } \alpha {\ } & 0 \\
			0 & 0 & 0 & \frac{1}{2} \bar{ \Psi } \Theta_+ & 0 & -  \bar{F} (x) 
		\end{matrix} \right), \\
		&\mathcal{H}_{- M N} &&= \left( 
		\begin{matrix}
			G_E & 0 & 0 & -2B G^{-1} & 2\Pi_- G^{-1} \bar{ \Psi } & 0 \\
			F^{-1}  ( x) \Psi & F^{-1}  ( x) & 0 & 0 & 0 & 0\\
			0 & 0 & -(\alpha^{-1})^T & 0 & 0 & 0\\
			2G^{-1} \bar{B} &  G^{-1}  \bar{ \Psi } F^{-1}  ( x) & 0 & G^{-1} & 0 & 0\\
			0 & 0 & 0 & -\frac{1}{2} \Psi \Theta_- & \bar{F} & 0\\
			0 & 0 & 0 & 0 & 0 & - \alpha^T
		\end{matrix}
		\right).
	\end{alignat}
	For the sake of readability, we have omitted both bosonic ($\mu, \nu, \rho,  ... $) and fermionic ($\alpha, \beta, \delta, ...$) indices. Matrices $\mathcal{H}_\pm, \Omega_{M N} \in SO(d,d)$ so they satisfy following identities \cite{oDD 1,oDD 2}
	\begin{equation}
		\mathcal{H}_\pm^T \Omega \mathcal{H}\pm = \Omega, \quad \Omega^2 = I, \quad s \det\mathcal{H}_\pm = I.
	\end{equation}
	Here, $s \det$ denotes super determinant.
	
	Main demand of T-duality in double space is that transformation laws (\ref{double t law z}) must have the same form for dual coordinate ${}^\star Z^A$
	\begin{equation}
		\pm \Omega_{M N} \partial_\pm {}^\star Z^N \cong {}^\star\mathcal{H}_{\pm M N} \partial_\pm {}^\star Z^N + {}^\star J_{\pm M}.
	\end{equation}
	Utilizing relation (\ref{conection z and z}) that connects starting double space coordinates with its dual we are able to obtain how generalized metric and double current are connected with their duals
	\begin{equation}
		{}^\star \mathcal{H}_{\pm M N} = {T_M}^P \mathcal{H}_{\pm P Q} {T^Q}_N, \qquad {}^\star J_{\pm M} =  {T_M}^N J_{\pm N}. \label{cur met}
	\end{equation} 
	Expanding part belonging to generalized metric, we have following matrices
	\begin{alignat}{2}
		&{}^\star\mathcal{H}_{+ M N} &&= \left(\begin{matrix}
			{}^\star G_E & 0 & 0 & -2{}^\star (B G^{-1}) & 0 & 2 {}^\star(\Pi_+ G^{-1}  \Psi) \\
			0 & {\ }  -{}^\star\alpha^{-1} {\ }  & 0 & 0 & 0 & 0 \\
			{}^\star (F^{-1}  ( x)   \Psi) & 0 & {}^\star F^{-1}  ( x)    & 0 & 0 & 0\\
			2 {}^\star ( G^{-1} \bar{B}) & 0 & {}^\star (G^{-1} \Psi F^{-1}  ( x) ) & {}^\star G^{-1} & 0 & 0 \\
			0 & 0 & 0 & 0 & {\ } {}^\star\alpha {\ } & 0 \\
			0 & 0 & 0 & \frac{1}{2} {}^\star(\bar{ \Psi } \Theta_+) & 0 & - {}^\star \bar{F} (x) 
		\end{matrix} \right), \\
		&{T_M}^P \mathcal{H}_{+ P Q} &&{T^Q}_N  = \left(  
		\begin{matrix}
			G^{-1} & 0 & 0 & 2 G^{-1} \bar{B} & 0 & G^{-1} \Psi F^{-1}  ( x) \\
			0 & {\ } \alpha {\ } & 0 & 0 & 0 & 0\\
			\frac{1}{2} \bar{ \Psi } \Theta_+ & 0 & -  \bar{F} (x) & 0 & 0 & 0\\
			-2B G^{-1} & 0 & 2 \Pi_+ G^{-1}  \Psi &	G_E & 0 & 0 \\
			0 & 0 & 0 & 0 & {\ }  -\alpha^{-1} {\ }  & 0\\
			0 & 0 & 0 & F^{-1}  ( x)   \Psi & 0 &  F^{-1}  ( x)    &\\
		\end{matrix}
		\right),\\
		&{}^\star\mathcal{H}_{- M N} &&= \left( 
		\begin{matrix}
			{}^\star G_E & 0 & 0 & -2{}^\star (B G^{-1}) & 2{}^\star(\Pi_- G^{-1} \bar{ \Psi }) & 0 \\
			{}^\star (F^{-1}  ( x) \Psi) & {}^\star F^{-1}  ( x) & 0 & 0 & 0 & 0\\
			0 & 0 & -{}^\star(\alpha^{-1})^T & 0 & 0 & 0\\
			2{}^\star (G^{-1}  \bar{B}) &  {}^\star (G^{-1}  \bar{ \Psi } F^{-1}  ( x)) & 0 & {}^\star G^{-1} & 0 & 0\\
			0 & 0 & 0 & -\frac{1}{2} {}^\star (\Psi \Theta_-) & {}^\star \bar{F} & 0\\
			0 & 0 & 0 & 0 & 0 & - {}^\star\alpha^T
		\end{matrix}
		\right),	\\
		&{T_M}^P \mathcal{H}_{- P Q} &&{T^Q}_N = 
		\left( 
		\begin{matrix}
			G^{-1} & 0 & 0 & 2G^{-1}  \bar{B} &  G^{-1}  \bar{ \Psi } F^{-1}  ( x) & 0\\
			-\frac{1}{2} \Psi \Theta_- &  \bar{F} & 0 & 0 & 0 & 0 \\
			0 & 0 & - \alpha^T & 0 & 0 & 0 \\
			-2B G^{-1} & 2\Pi_- G^{-1}  \bar{ \Psi } & 0 & 	G_E & 0 & 0 \\
			0 & 0 & 0 & F^{-1}  ( x) \Psi & F^{-1}  ( x) & 0\\
			0 & 0 & 0 & 0 & 0 & -(\alpha^{-1})^T\\
		\end{matrix}
		\right).
	\end{alignat}
	We have again omitted indices in the components for the sake of readability. To find background fields in T-dual theory we compare elements from these matrices.
	For now we will focus on $+$ chirality sector where we read of following T-dual fields
	
	\begin{alignat}{2}
		&{}^\star G_E^{\mu\nu} = G^{\mu\nu}, \quad &&{}^\star G_{\mu\nu} = G_{E\mu\nu}, \\
		&{}^\star (\alpha^{-1})^{\alpha\beta} = -\alpha^{\alpha\beta}, \quad &&{}^\star \alpha_{\alpha\beta} = - (\alpha^{-1})_{\alpha\beta},\\
		&{}^{\star} \bar{B}^{\mu\nu} = - (G_E^{-1} B G^{-1})^{\mu\nu},	\quad &&{}^\star B^{\mu\nu} = - (G^{-1} \bar{B} G_E^{-1} )^{\mu\nu}, \\
		& {}^\star \bar{\Pi}_+^{\mu\nu} = {}^{\star} \bar{B}^{\mu\nu} + \frac{1}{2} {}^{\star} G^{\mu\nu}, &&\frac{1}{4}\Theta_-^{\mu\nu}=  - (G_E^{-1} B G^{-1})^{\mu\nu} + \frac{1}{2}  G_E^{\mu\nu}, \label{dif2}   \\
		&{}^\star \Theta_{-\mu\nu} = 4 \bar{\Pi}_{+\mu\nu}, \label{dif1}\\
		& {}^\star (F^{-1})^{\alpha\beta} (x) = -\bar{F}^{\alpha\beta}(x), && {}^\star (F^{-1})^{\alpha\beta} (x) = -F(x)^{\alpha\beta} - \frac{1}{2} \Psi_\mu^\alpha \Theta_-^{\mu\nu}  \bar{ \Psi }_\nu^\beta, \label{fb2}\\ 
		&{}^\star \bar{F}_{\alpha\beta}(x) = -(F^{-1})_{\alpha\beta} (x), \label{fb1}\\
		&{}^\star  \Psi^\nu_\alpha = -\frac{1}{2} (\bar{F}^{-1})_{\alpha\beta}(x) \bar{ \Psi }^\alpha_\mu \Theta_+^{\mu\nu},\ \ \  &&{}^\star  \Psi^\nu_\alpha = - \frac{1}{2}(F^{-1})_{\alpha\beta} (x) \Psi_\mu^\beta\bar{\Theta}_-^{\mu\nu},  \\
		&{}^\star \bar{ \Psi }^\mu_\alpha = \frac{1}{2}( F^{-1})_{\alpha\beta}(x) \Psi_\nu^\beta \bar{\Theta}_+^{\nu\mu}, && {}^\star \bar{ \Psi }^\mu_\alpha =\frac{1}{2}\bar{\Theta}_-^{\mu\nu}  \bar{ \Psi }_\nu^\beta(F^{-1})_{\beta\alpha}(x) .
	\end{alignat}
	
	From $-$ chirality sector we obtain the same relationships, only difference is in relations (\ref{dif2}) and (\ref{dif1})
	\begin{alignat*}{2}
		& {}^\star \bar{\Pi}_-^{\mu\nu} = {}^{\star} \bar{B}^{\mu\nu} - \frac{1}{2} {}^{\star} G^{\mu\nu}, \qquad  &&\frac{1}{4}\Theta_+^{\mu\nu}=  - (G_E^{-1} B G^{-1})^{\mu\nu} - \frac{1}{2}  G_E^{\mu\nu},   \\
		&{}^\star \Theta_{+\mu\nu} = 4 \bar{\Pi}_{-\mu\nu},
	\end{alignat*}
	while relations (\ref{fb2}) and (\ref{fb1}) have flipped sign.
	
Having examined generalized metric, we shift our focus now on transformations of double current. Expanding the part for double currents in eq (\ref{cur met}) we have

\begin{alignat}{2}
	J_{+M} = \left( \begin{matrix}
		2{(\Pi_+ G^{-1})_\mu}^\nu \\
		0 \\
		0 \\
		G^{\mu\nu} \\
		0\\
		-\frac{1}{2} \bar{ \Psi }_\mu^\alpha \Theta_+^{\mu\nu}
	\end{matrix} \right) J_{+\nu}, \qquad
	J_{-M} = \left( \begin{matrix}
		2{(\Pi_- G^{-1})_\mu}^\nu \\
		0 \\
		0 \\
		G^{\mu\nu} \\
		-\frac{1}{2} \bar{ \Psi }_\mu^\alpha \Theta_-^{\mu\nu}\\
		0
	\end{matrix} \right) J_{-\nu}.
\end{alignat}	
Where we denoted with $J_{\pm\nu}$
\begin{align}
 J_{+\nu}	&= (\theta^\alpha    +   \Psi_\rho^\alpha x^\rho ) {(f^{-1}C)_{\nu\alpha}}^\beta \partial_+ \bar{z}^\beta, \\
 J_{-\nu}  &= (\bar{ \theta }^\alpha + x^\rho \bar{ \Psi }_\rho^\alpha) {(f^{-1}C)_{\nu\alpha}}^\beta \partial_- z^\beta.
\end{align}	

Under T-duality double currents transform as

\begin{align}
	{}^\star J_{+M} = \left( \begin{matrix}
		{}^\star G^{\mu\nu} \\
		0\\
		-\frac{1}{2} {}^\star(\bar{ \Psi }_\mu^\alpha \Theta_+^{\mu\nu})\\
		2{}^\star{(\Pi_+ G^{-1})_\mu}^\nu \\
		0 \\
		0 	\end{matrix} \right) J_{+\nu}, \qquad  
		{}^\star J_{-M} = \left( \begin{matrix}
		{}^\star G^{\mu\nu} \\
		-\frac{1}{2} {}^\star (\bar{ \Psi }_\mu^\alpha \Theta_-^{\mu\nu})\\
		0 \\
		2{}^\star{(\Pi_- G^{-1})_\mu}^\nu \\
		0 \\
		0 \\
		\end{matrix} \right) J_{-\nu}.
\end{align}	
T-dual currents have the same $J_{\pm\nu}$ factors, however the vector components are now different.

\section{Conclusion}

In this paper we analyzed T-dualization of type II superstring in pure spinor formulation. We worked with string that propagates in background fields that are all constants except Ramond-Ramond field, which has infinitesimal dependence on bosonic coordinates $x^\mu$. This choice of fields and emergence of non-commutative dual theory has already been analyzed in articles \cite{Nikolic Obric 3,Nikolic Obric 1,Obric Nikolic double space}. Here we expanded the story that has been started in these papers by examining fully T-dualized theory in context of double space formalism.

We started with brief overview of Buscher procedure and acquisition of T-dual theory. Compared to work done in \cite{Nikolic Obric 3}, here we have performed both fermionic and bosonic duality at the same time. Before Buscher T-duality procedure could be applied to our model we noticed that we had additional local symmetry in theory which removed terms that were proportional to the $\partial_+ \theta^\alpha$ and $\partial_- \bar{\theta}^\alpha$. This symmetry needed to be gauge fixed and this was done with BRST formalism. Procedure for obtaining T-dual theory was the same for both fermionic and bosonic coordinates. We localized global translational invariance of the action. This was done by replacing partial derivatives with covariant ones and by introducing invariant coordinate as replacement for coordinates appearing in RR field. Covariant derivatives introduced additional gauge fields into the action which gave us additional degrees of freedom. These new degrees of freedom were removed with help of Lagrange multipliers. By gauge fixing local translational symmetry we obtained gauge fixed action which was only a function of gauge fields and Lagrange multipliers. Finding equations of motion for Lagrange multipliers, solving them and reintroducing them back into gauge fixed action we can obtain starting action. Finding equations of motions for gauge fields and inserting them into gauge fixed action we obtain T-dual action. Combining these two sets of equations of motion we obtain T-dual transformation laws that connect starting and dual theory. Because we had coordinate dependence in RR field our equations of motion contained additional terms called $\beta^{\pm}$ functions. These functions are source of non-commutativity that arises in dual theory \cite{Nikolic Obric 1,A1,A2,A3,A4,A5,A6,A7}. 

Second part of the paper focused on development of double space formulation for this model. We began by finding inverse T-dual transformation laws and separating them and starting tramsformation laws into two cirality sectors. These laws were then transcribed into notation that was suitable for double space. This was done by decomposing tensors $\bar{\Pi}_\pm$ and $\Theta_\mp$, former decomposed into "improved Kalb-Ramond field" and metric tensor while laters decomposition included effective metric. In addition to this, there also appeared a term which we interpreted as an "improved RR field". Having transcribed transformation laws into this form we introduced double coordinate $Z^M$ which spanned double space. Double coordinate is a vector which was composed of starting and dual coordinates, that is $Z^M = ( x^\mu, \theta^\alpha, \bar{ \theta }^\alpha, y_\mu z_\alpha, \bar{z}_\alpha   )^T$. By rewriting T-dual transformation laws via double coordinate we introduced two additional objects into the theory, generalized metric $\mathcal{H}_\pm$ and double current $J_\pm$. Both of these objects have coordinate dependence and they differ based in which chirality sector we are working.

T-duality in double space  is expressed as a permutation of coordinates. By imposing rule that T-dual double coordinate satisfy the same equations of motion as starting double coordinates and that they transform as ${}^\star Z^M = {T^M}_N Z^N$ under T-dual transformations, we were able to determine how generalized metric and double current transform under same transformations. Comparing transformed generalized metric with starting one we obtained a rules how background fields transform. These results are the same as ones obtained by standard analytical methods in \cite{Nikolic Obric 3}. For double current we obtained that under T-dualization we have that its vector components switch places.

It is useful to compare results that we obtained here with results from paper \cite{Nikolic double space}. In cited paper author performed T-dualization in double space of the model which had all fields constant, including RR field. There were also obtained two generalized metrics $\mathcal{H}_\pm$ that depended on chirality. Compared to generalized metric we have here we notice that only difference comes from coordinate dependent part of the fields. However, main difference that emerges is in appearance of double current. In \cite{Nikolic double space}, all fields were packed into $\mathcal{H}_\pm$ and double current does not exist. In our paper, due to existence of $\beta$ functions we have emergence of double current that encodes this information. This is analogous to the work done in \cite{Obric Nikolic double space}, except in that paper double space contained only bosonic coordinates.

\end{document}